\documentclass[pre,aps,twocolumn,showpacs]{revtex4-2}
\usepackage{graphicx,epstopdf}
\usepackage{dcolumn}
\usepackage{bm}
\usepackage{color}
\usepackage{xcolor}
\usepackage{float}
\usepackage{booktabs}
\usepackage{balance}
\usepackage{titlesec}
\usepackage{setspace}
\usepackage{graphics}
\usepackage{wrapfig,lipsum}
\usepackage{amssymb}
\usepackage{amsmath}
\usepackage{calrsfs}
\usepackage{wasysym}
\usepackage{wrapfig,blindtext}
\usepackage{sidecap}
\usepackage{multirow}   
\usepackage{siunitx}    
\usepackage{titlesec}
\usepackage{booktabs}
\usepackage{xcolor}
\usepackage{microtype}
\usepackage{bm}
\usepackage{hyperref}
\titlespacing{\section}{0pt}{10pt}{6pt}
\titlespacing{\subsection}{0pt}{6pt}{4pt}
\titlespacing{\subsubsection}{0pt}{4pt}{4pt}
\usepackage[caption=false]{subfig}

\newcommand{\ProT}{ProT$\alpha$}
\newcommand{\kB}{k_{\rm B}}

\begin{document}


\title{Non-Maxwellian Short-Time Stress Response of a Charge-Complementary Prothymosin-$\alpha$–Histone H1 Condensate}
\author{Aniket Bhattacharya$^{*}$}
\affiliation{Department of Physics, University of Central Florida, Orlando, Florida 32816-2385, USA}
\thanks{Author to whom correspondence should be addressed}
\email{Aniket.Bhattacharya@ucf.edu}
\date{\today}

\begin{abstract}
We calculate the stress-relaxation function and frequency-dependent
mechanical moduli of a nearly charge-neutral condensate composed of
50 Prothymosin-$\alpha$ and 40 Histone H1 molecules. The proteins are
represented by a single-bead-per-residue coarse-grained model combining
the HPS hydropathy model for disordered regions with a G\={o}-type
model for the globular domain of Histone H1. Production trajectories
of 980~ns were generated at volumes obtained from NPT equilibration
over pressures of 2--12~bar. The Green--Kubo analysis used approximately
$5\times10^{7}$ stress-tensor samples stored at intervals of 0.02~ps.
The first negative minimum of $G(t)$ remains at
$t_{\min}\simeq0.27$~ps, while its magnitude increases by a factor of
approximately 2.25 with pressure. The intersection of the storage and
loss moduli is similarly pressure independent, with
$\omega^{*}\simeq1.3\times10^{13}$~rad~s$^{-1}$ and
$\omega^{*}t_{\min}/\pi=1.110\pm0.005$. These time- and
frequency-domain features therefore identify the same short-time
stress-response scale. Additional simulations demonstrate that the
negative stress minimum is suppressed by
increasing Langevin friction but is insensitive
to halving the integration timestep.
By contrast, the chain-center mean-squared
displacements remain subdiffusive over
$10^4$--$10^5$~ps, with effective exponents
$\alpha\simeq 0.82$--$0.91$.
The local logarithmic exponent exhibits an
intermediate-time minimum followed by a
recovery toward Fickian diffusion.
The spectral crossover thus probes local stress recoil on timescales far shorter than those governing collective molecular relaxation and terminal condensate rheology.
The results open new avenues for developing
dynamically calibrated coarse-grained approaches
to protein-condensate rheology.
\end{abstract}

\vfill
\maketitle
\section{Introduction}
\label{sec:introduction}

Biomolecular condensates formed by intrinsically disordered proteins span a
wide range of mechanical behaviors, from rapidly relaxing liquid droplets to
viscoelastic and aging materials whose response evolves over much longer
timescales ~\cite{shin2017liquid,alberti2019considerations,FUS_viscoelastic}. Relating this macroscopic response to the
underlying molecular interactions remains a central problem in condensate
physics and in the design of sequence-programmable soft
materials~\cite{condensate_viscosity}. Many current descriptions emphasize short-range cohesive
interactions, including aromatic, cation--$\pi$, and hydrophobic contacts
\cite{FUS_viscoelastic,dignon2018sequence,tesei2021accurate,watanabe2025diffusion}. By comparison, the mechanical response of condensates
assembled predominantly through long-range interactions between highly
charged disordered chains is less well characterized, despite the importance
of such proteins in chromatin organization and transcriptional regulation
~\cite{olsen2017behaviour,borgia2018extreme,chowdhury2023driving}.

The complex formed by Prothymosin-$\alpha$ (ProT$\alpha$) and Histone H1
provides a particularly simple example of charge-complementary association.
ProT$\alpha$ is highly negatively charged, whereas Histone H1 carries a large
positive charge distributed over a folded globular domain and two disordered
tails. Their association does not require a unique folded interface and can
retain substantial conformational disorder ~\cite{borgia2018extreme,chowdhury2023driving}. The absence of
a unique binding registry, together with the conformational entropy cost of
maintaining an extended multivalent junction, provides a plausible physical
bias toward continual rearrangement rather than permanent cross-linking.
This argument is qualitative, however: multivalency and rapid rebinding can
also prolong molecular association, so chain entropy alone does not determine
a mechanical relaxation time.

The model considered here is an intentionally idealized limiting case of this
charge-driven assembly. Electrostatic screening is represented through an
effective screened Coulomb interaction, but counterions are not included as
explicit dynamical degrees of freedom. Explicit ions could alter the effective
interchain attraction through screening, condensation, partitioning, and
counterion release, while also introducing additional frictional and
relaxational processes. Consequently, their inclusion could shift or broaden
features of the viscoelastic spectrum. Neither the direction nor the magnitude
of such a change can be inferred uniquely from the present calculation,
particularly because screening is already incorporated implicitly. The
frequencies reported below should therefore be interpreted as properties of
the present counterion-free coarse-grained limit, rather than as quantitative
predictions for physiological electrolyte conditions.

In a related structural and dynamical study~\cite{bhattacharya2026structure}, we characterized the structure, diffusion,
and chain relaxation of the same nearly charge-neutral ProT$\alpha$--H1
condensate. Intermolecular contacts exchanged on subnanosecond timescales,
whereas global chain relaxation extended over tens to more than one hundred
nanoseconds. The chain relaxation was stretched rather than single
exponential, and the center-of-mass motion was subdiffusive over the accessible
intermediate-time regime. These observations established a broad separation
between local exchange and collective chain relaxation, but they did not
determine how that hierarchy appears in the frequency-dependent mechanical
response.

Here we restrict the analysis to three complementary observables. First, we
calculate the shear-stress relaxation modulus $G(t)$ from the Green--Kubo
stress autocorrelation and examine its dependence on pressure (Fig.~1).
Second, we transform $G(t)$ to obtain the storage and loss moduli,
$G'(\omega)$ and $G''(\omega)$, and identify the reproducible spectral
intersection $G'(\omega^*)=G''(\omega^*)$ (Fig.~2). Third, we use trajectories
of approximately $1~\mu\mathrm{s}$ to assess whether the long-time chain
motion remains anomalous or progresses toward terminal diffusion
(Figs.~4 and 5). We also examine the sensitivity of the short-time
mechanical response to the Langevin friction
coefficient and integration timestep (Fig.~3).

Across the pressures considered, compression changes the magnitude of the
mechanical response much more strongly than the position of the spectral
intersection. The corresponding value $1/\omega^*\simeq77~\mathrm{fs}$ is
exceptionally short relative to contact-exchange and global chain-relaxation
times. We therefore interpret it as a model-dependent, high-frequency
signature of short-time stress recoil, distinct from the much
slower relaxation associated with intermolecular contact exchange or
cluster rearrangement. The combined results in Figs.~1--5 reveal
a hierarchy of dynamical processes in which
local stress recoil, intermolecular contact
exchange, and collective chain relaxation
occur on widely separated timescales.
\section{Model and Methods}
\subsection{Simulation Model and Trajectories}

The coarse-grained simulation model, system composition,
equilibration protocol, and production trajectory details
are described in our related structural and dynamical
study~\cite{bhattacharya2026structure}; we summarize here the
features relevant to the mechanical response calculations.

The system consists of 50 \ProT\ and 40 Histone H1 chains
in a cubic simulation box with periodic boundary
conditions, simulated at $T=300$~K using the stochastic
dynamics integrator in GROMACS~\cite{berendsen1995gromacs}.
Each residue is represented as a single C$_\alpha$ bead.
The backbone bond lengths are constrained using the
\texttt{all-bonds} option in GROMACS, thereby eliminating
harmonic backbone stretching as an active dynamical
degree of freedom.

Interactions among disordered residues use the HPS
hydropathy-scale coarse-grained
potential~\cite{dignon2018sequence}, and the folded
globular domain of Histone H1 is described by a
G\={o}-type native-contact
model~\cite{go1983theoretical}.
Electrostatic interactions between charged residues
are modeled using a Debye--H\"uckel potential,
\begin{equation}
U_{\mathrm{el}}(r_{ij}) =
\frac{q_iq_j}{4\pi\epsilon_0\epsilon_r r_{ij}}
\exp(-\kappa r_{ij}),
\label{eq:electrostatic}
\end{equation}
where $q_i$ and $q_j$ are the charges of residues
$i$ and $j$, respectively. The relative dielectric
constant is $\epsilon_r=80$, and the inverse Debye
screening length is $\kappa=1.319$~nm$^{-1}$,
corresponding to a screening length of
$\lambda_D=0.758$~nm and an effective ionic strength
of approximately 165~mM at $T=300$~K.
The electrostatic potential and its derivative are
implemented through a user-defined interaction table
in GROMACS, with a cutoff distance of 2.5~nm.
No explicit counterions are included in the model.

Production trajectories of 980~ns duration were
generated at six densities corresponding to pressures
$P=2,4,6,8,10$, and $12$~bar in the NVT ensemble at
the equilibrium box volumes determined from prior
NPT runs. The integration timestep was
$\Delta t=0.01$~ps, and the Langevin relaxation
time was $\tau_t=5.0$~ps, corresponding to a
friction parameter $\gamma=\tau_t^{-1}=0.2$~ps$^{-1}$.
The six state points considered here represent
progressively compressed states of the same
charge-complementary protein assembly.
The pressures serve as labels for the corresponding
densities in the NVT simulations.
The objective of the present study is to characterize
the mechanical response of this protein assembly
and its dependence on density, rather than to
determine the equilibrium coexistence densities
or the phase diagram of the protein mixture.

To investigate the sensitivity of the short-time
mechanical response to the dynamical parameters,
three additional NVT simulations of 100~ns
duration were performed at the density
corresponding to $P=2$~bar.
Two simulations (runs A and B) employed reduced
Langevin relaxation times of $\tau_t=1.0$ and
0.1~ps, respectively, while retaining
$\Delta t=0.01$~ps.
A third simulation (run C) employed a reduced
integration timestep of $\Delta t=0.005$~ps
while retaining $\tau_t=5.0$~ps.
All interaction parameters and the simulation
box volume were kept unchanged.
For comparison, a 100~ns segment of the original
production trajectory was designated as run O. The results of these four runs (O, A, B, and C)
are compared in Fig.~\ref{fig:friction-timestep}.
\subsection{Green-Kubo Calculation of $G(t)$ and $G^*(\omega)$}
The time-dependent shear relaxation modulus $G(t)$ is obtained from
the Green-Kubo relation~\cite{allen2017computer,evans2008statistical}:
\begin{align}
G(t) &=
\frac{V}{3\kB T}
\sum_{\alpha < \beta}
\left\langle
\delta\sigma_{\alpha\beta}(t)\,
\delta\sigma_{\alpha\beta}(0)
\right\rangle
\label{eq:GK}
\\
\delta\sigma_{\alpha\beta}(t)
&=
\sigma_{\alpha\beta}(t)
-\left\langle\sigma_{\alpha\beta}\right\rangle
\label{eq:delta_sigma}
\end{align}

where, $\langle \cdot \cdot \cdot \rangle$ denotes an average over all frames,
and the sum runs over the three independent off-diagonal components
of the pressure tensor ($\alpha\beta \in \{xy, xz, yz\}$), $V$ is
the simulation box volume, $\kB$ is Boltzmann's constant, and $T$
is temperature. Averaging over the three off-diagonal components
improves statistical precision, approaching a factor of $\sqrt{3}$ when the components are statistically independent.

The off-diagonal pressure tensor components $\sigma_{xy}(t)$,
$\sigma_{xz}(t)$, and $\sigma_{yz}(t)$ are extracted from the
GROMACS energy file (\texttt{.edr}) using \texttt{gmx energy},
selecting the \texttt{Pres-XY}, \texttt{Pres-XZ}, and
\texttt{Pres-YZ} entries. 

The autocorrelation function in Eq.~\eqref{eq:GK} is computed
using the multiple-time-origin averaging method: for a trajectory
of total length $T_{\rm traj}$, we compute
\begin{equation}
\begin{split}
&\langle \delta\sigma_{\alpha\beta}(t)
\delta\sigma_{\alpha\beta}(0)\rangle\\
&=\frac{1}{T_{\mathrm{traj}}-t}
\int_0^{T_{\mathrm{traj}}-t}
\delta\sigma_{\alpha\beta}(t'+t)
\delta\sigma_{\alpha\beta}(t')\,dt'.
\end{split}
  \label{eq:SACF}
\end{equation}

implemented efficiently via the fast Fourier transform (FFT) using
the Wiener-Khinchin theorem.

The 980 ns trajectories provide sufficient statistics to calculate $G(t)$ directly from the raw stress data. To assess smoothness and convergence, we compared the raw correlation function with smoothed and tapered representations, as shown in Fig. 1. The frequency-dependent moduli were calculated using both the raw and tapered forms of $G(t)$.
Convergence of $G(t)$ is assessed by (i)~comparing results obtained by dividing the
trajectory into 5 and 10 non-overlapping blocks, 
(ii)~monitoring
the running time integral $\int_0^{t_{\rm max}} G(t)\,dt$ as a
function of upper integration limit $t_{\rm max}$, and (iii)~checking
consistency between the three off-diagonal components. Statistical
uncertainty in $G(t)$ is estimated as the standard error across
the three components and across non-overlapping trajectory segments.

The complex shear modulus $G^*(\omega) = G'(\omega) + iG''(\omega)$
is obtained from the one-sided Fourier transform of $G(t)$:
\begin{equation}
  G^*(\omega)
  = i\omega \int_0^\infty G(t)\,e^{-i\omega t}\,dt,
  \label{eq:Gstar}
\end{equation}
with the storage and loss moduli given by
$G'(\omega)=\mathrm{Re}[G^*(\omega)]$ and
$G''(\omega)=\mathrm{Im}[G^*(\omega)]$, respectively.
The integral is evaluated numerically using the
trapezoidal rule over a finite correlation-time
interval $0\leq t\leq t_{\max}$. To suppress
truncation artifacts, we also calculate the moduli
using a one-sided raised-cosine taper:
\begin{equation}
G^*(\omega)\approx i\omega
\int_0^{t_{\max}}
G(t)w(t/t_{\max})e^{-i\omega t}\,dt,
\label{eq:tapered_transform}
\end{equation}
where
\begin{equation}
w(x)=\frac{1}{2}\left[1+\cos(\pi x)\right],
\qquad 0\leq x\leq 1.
 \label{eq:window}
\end{equation}
This taper preserves the initial value $G(0)$
and smoothly suppresses the correlation function
at the upper integration limit. Note that
$t_{\max}$ is the correlation-time cutoff and
is distinct from the total trajectory duration
$T_{\mathrm{traj}}$.
For the pressure-dependent production trajectories,
the correlation-time cutoff was determined from
the onset of the noise-dominated regime of the
stress autocorrelation function.

For each 980~ns production trajectory, the stress
tensor components were saved at intervals of
0.02~ps, yielding approximately $5\times10^7$
samples.

For the additional 100~ns simulations (runs A, B,
and C), the stress tensor components were saved
at intervals of 0.01~ps, yielding approximately
$10^7$ samples per trajectory.
For comparison, run O contains approximately
$5\times10^6$ stress samples at intervals of
0.02~ps.
The stress autocorrelation functions were
calculated using five non-overlapping trajectory
blocks for this comparison.
The frequency-dependent moduli shown in
Fig.~\ref{fig:friction-timestep} were calculated
without smoothing or tapering using
$t_{\max}=100$~ps.
Reducing $t_{\max}$ to 50~ps did not appreciably
alter the principal spectral features.
\subsection{Diffusive dynamics and chain mobility}
\label{sec:MSD-method}
To characterize chain mobility and complement the
stress-relaxation analysis, we calculated the mean-squared displacement
(MSD) of the chain centers of mass for both species.
An FFT-based
algorithm~\cite{calandrini2011nmoldyn} was applied to the internally
unwrapped, frame-to-frame-continuous center-of-mass trajectory of each
chain. The \texttt{.xtc} trajectories were saved every 1000 simulation
steps, corresponding to a time interval of 10~ps between stored
configurations. The MSDs were averaged separately over all 50
Prothymosin-$\alpha$ (P) chains and all 40 Histone H1 (H) chains. A
combined P+H average was also calculated.
The MSD is defined as
\begin{equation}
  \mathrm{MSD}(t)
  =
  \left\langle
  \left|
  \mathbf{R}_{i}(t_0+t)-\mathbf{R}_{i}(t_0)
  \right|^2
  \right\rangle_{i,t_0},
  \label{eqn:MSD-method}
\end{equation}
where $\mathbf{R}_{i}$ is the unwrapped center-of-mass position of
chain $i$, and the average is taken over chains and time origins.

The time-dependent effective exponent was determined from the local
logarithmic slope
\begin{equation}
  \alpha_{\mathrm{eff}}(t)
  \equiv
  \frac{d\log[\mathrm{MSD}(t)]}{d\log t}.
  \label{eqn:alpha-method}
\end{equation}
Normal Fickian diffusion corresponds to
$\alpha_{\mathrm{eff}}(t)\rightarrow 1$, whereas
$\alpha_{\mathrm{eff}}(t)<1$ indicates subdiffusive motion over the
corresponding lag-time interval. The local logarithmic exponent was evaluated
using a centered linear regression in logarithmic
coordinates over a window of 0.5 decades.

To quantify the intermediate-time behavior,
a single effective exponent $\alpha$ was obtained
by fitting
\begin{equation}
\mathrm{MSD}(t)\propto t^\alpha
\end{equation}
over the common interval
$10^4 \leq t \leq 10^5$~ps using linear
least-squares regression in logarithmic
coordinates.

To estimate the statistical uncertainty in
$\alpha$, each 980~ns trajectory was divided
into four non-overlapping blocks of approximately
245~ns each. The MSD was calculated independently
for each block, and the effective exponent was
obtained using the same fitting interval.
The estimated standard error was calculated as
$s_\alpha/\sqrt{N_b}$, where $s_\alpha$ is the
sample standard deviation of the block exponents
and $N_b=4$.

Table~\ref{tab:msd-exponents} reports the effective
exponents obtained from the full trajectories
together with their estimated block standard
errors.

\subsection{Computational Details}
All analysis scripts will be made publicly available in a \texttt{GitHub repository} upon publication.
\section{Results}
The principal results are presented in four parts.
First, we examine the short-time shear-stress
relaxation and its first negative minimum.
We then compare this time-domain feature with
the intersection of the storage and loss moduli.
Next, we examine the sensitivity of the short-time
mechanical response to the Langevin friction
coefficient and integration timestep.
Finally, we use the mean-squared displacements
and their local logarithmic exponents to
characterize the much slower translational
dynamics of the Prothymosin-$\alpha$ and
Histone H1 chains.

\subsection{Short-time stress relaxation}
\label{sec:Green-Kubo}

\begin{figure*}[t]
  \centering
  \includegraphics[width=0.32\textwidth]{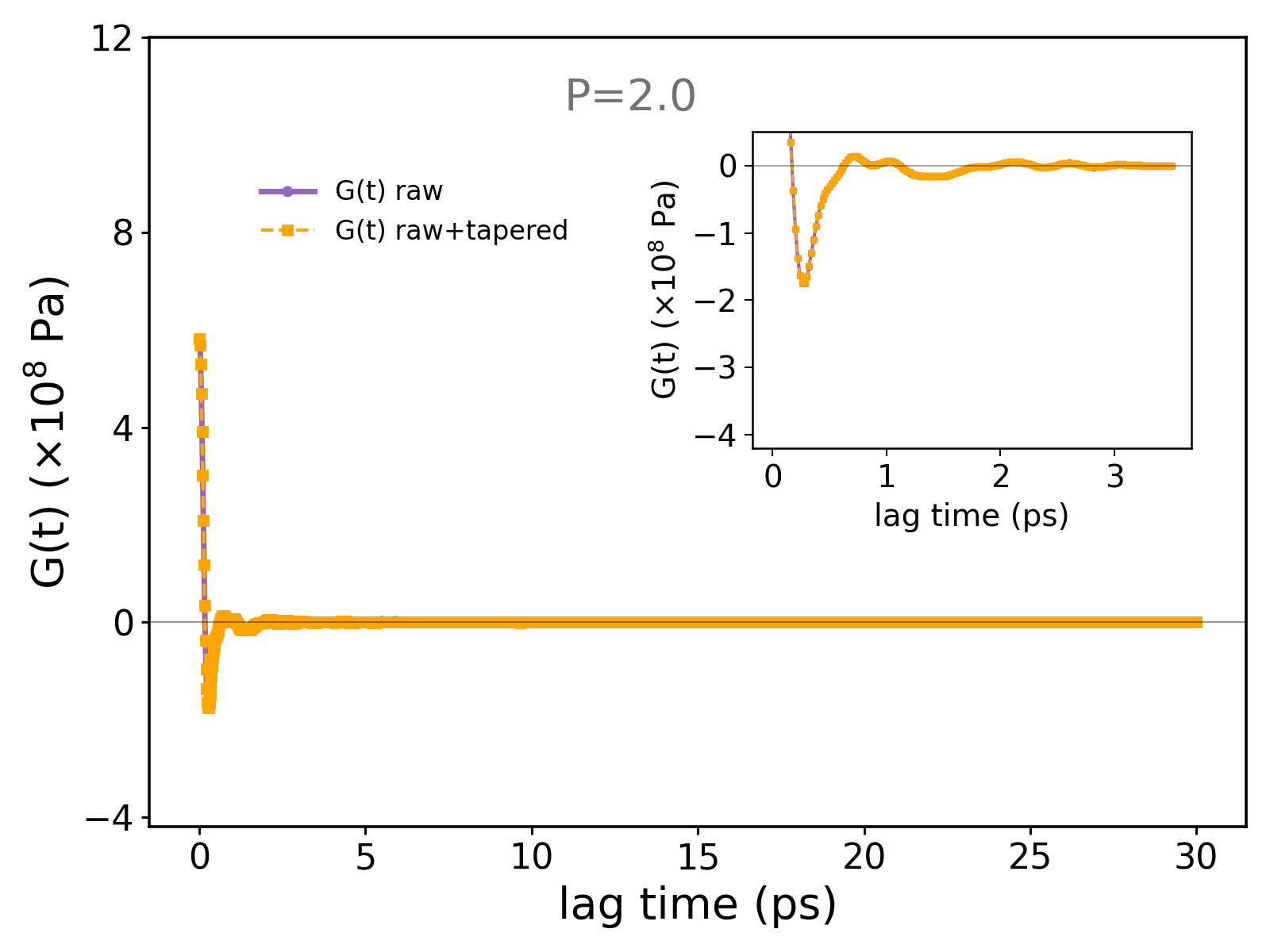}
  \includegraphics[width=0.32\textwidth]{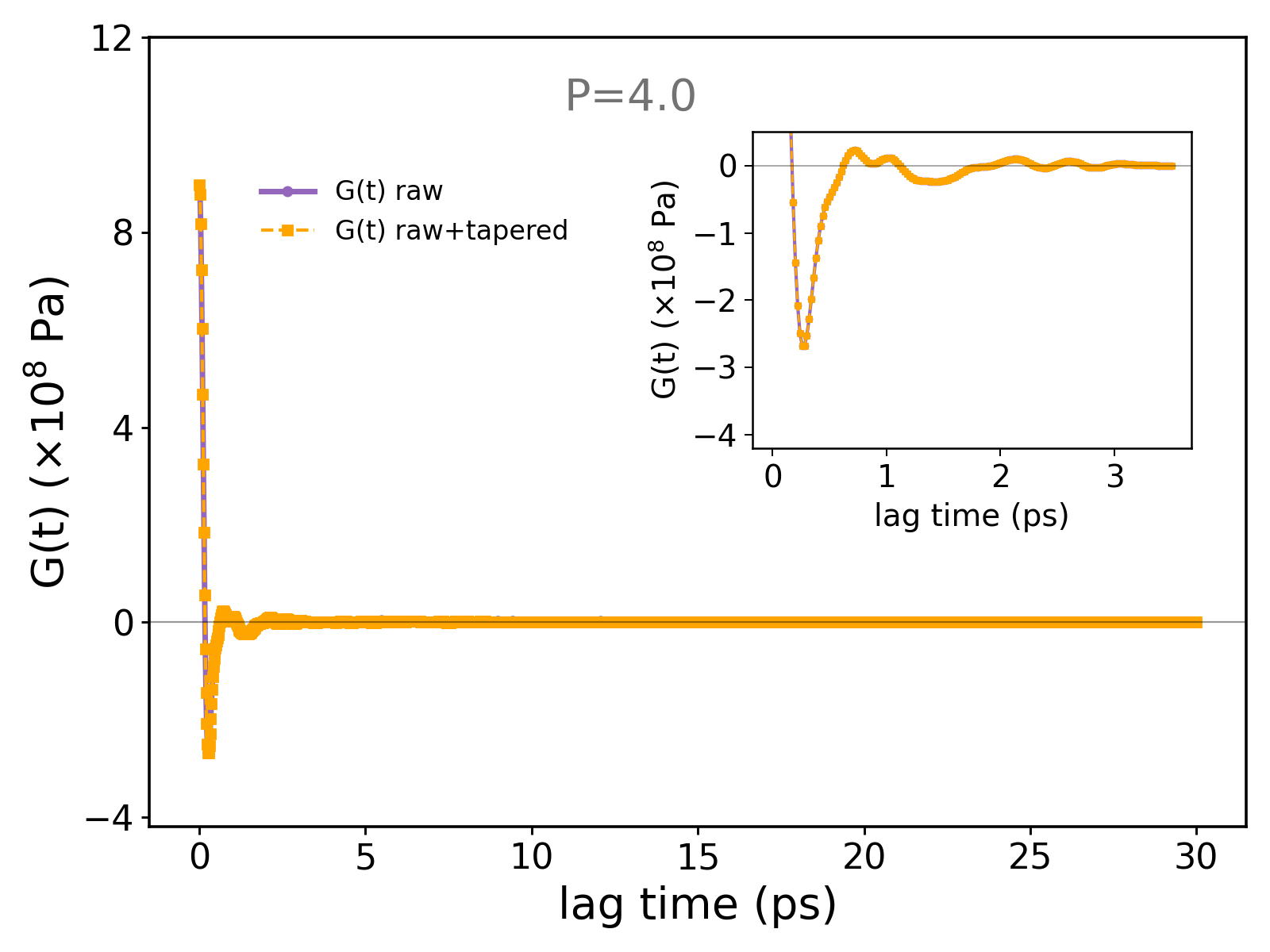}
  \includegraphics[width=0.32\textwidth]{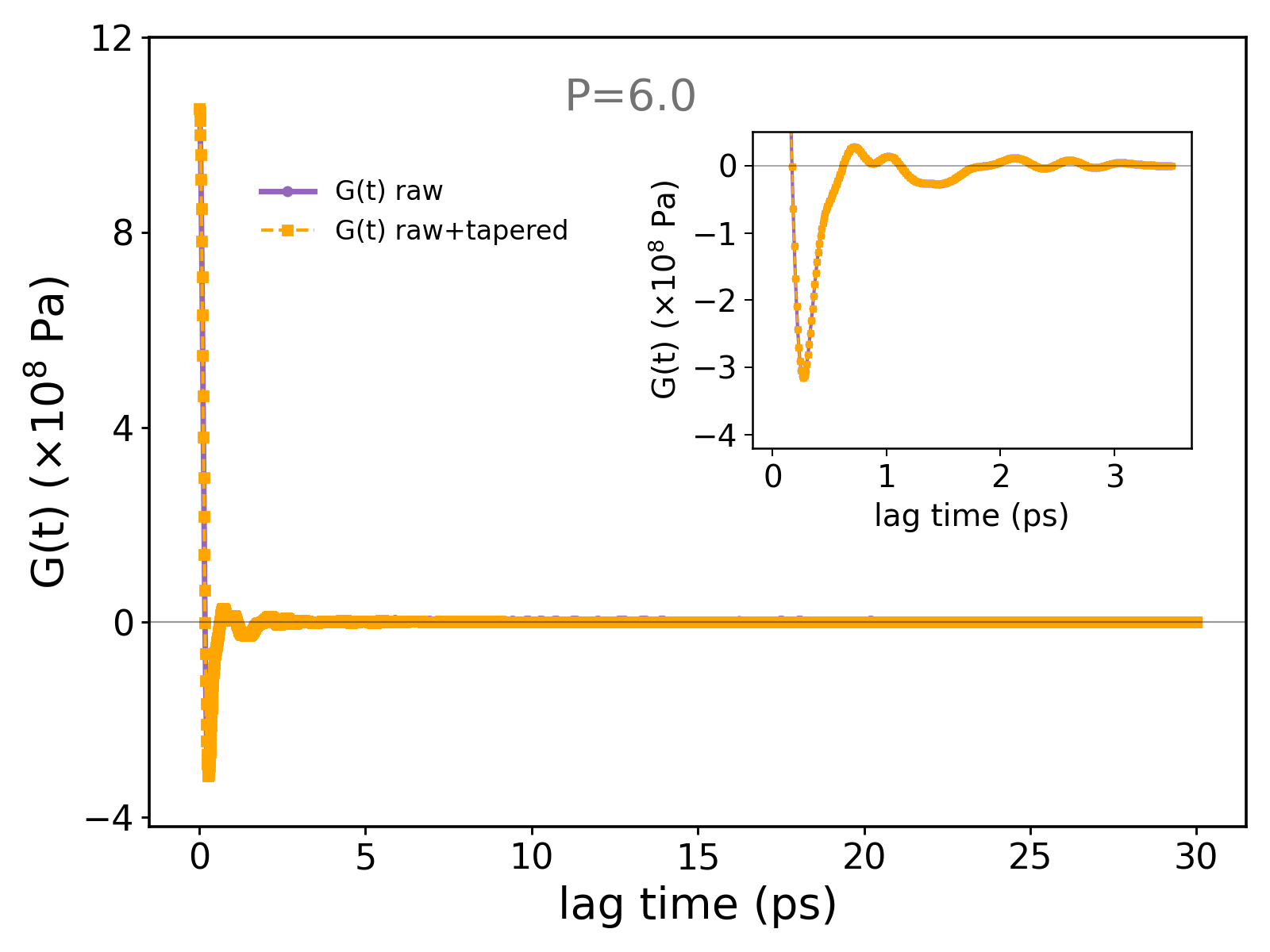}
  \includegraphics[width=0.32\textwidth]{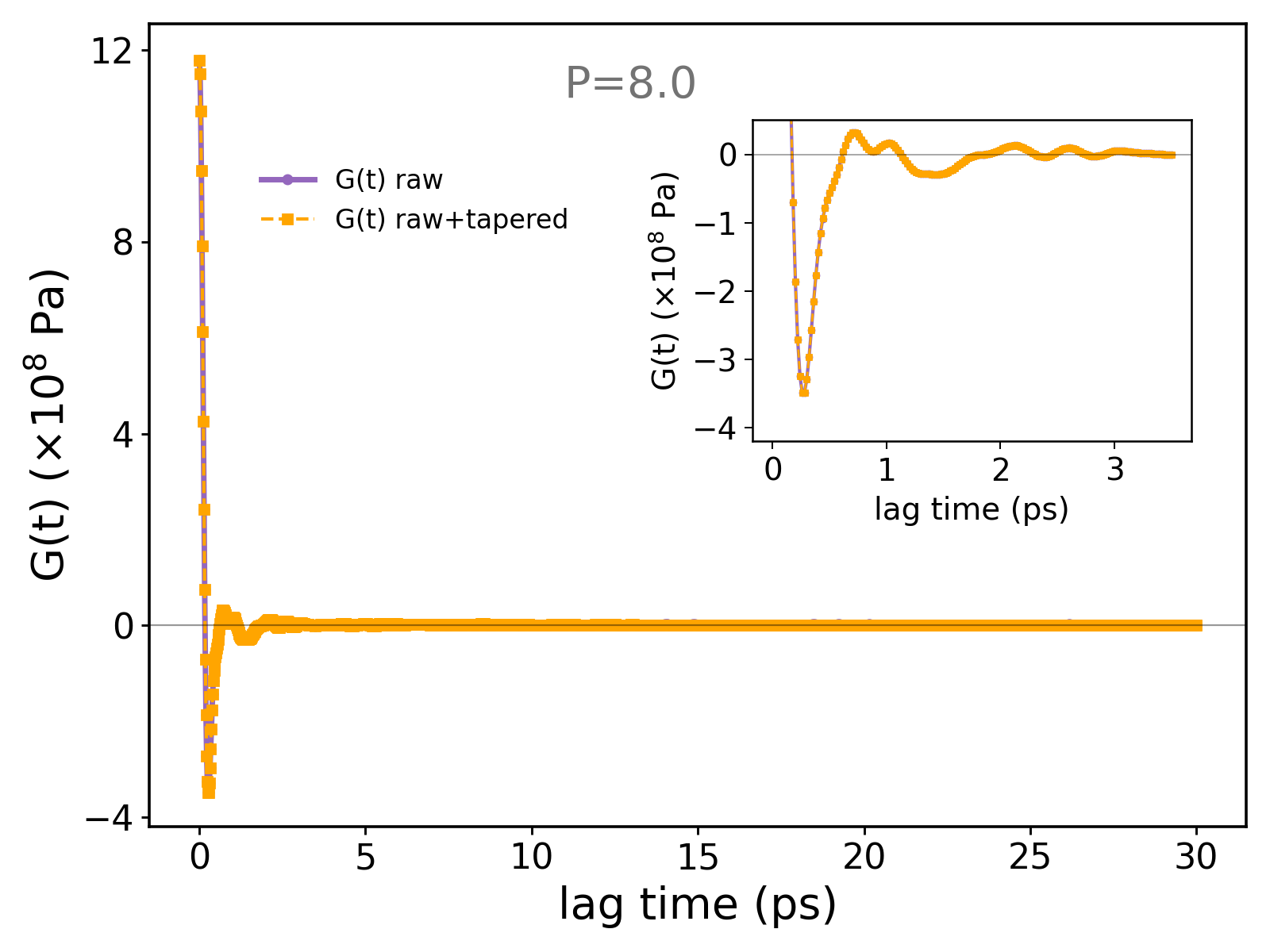}
  \includegraphics[width=0.32\textwidth]{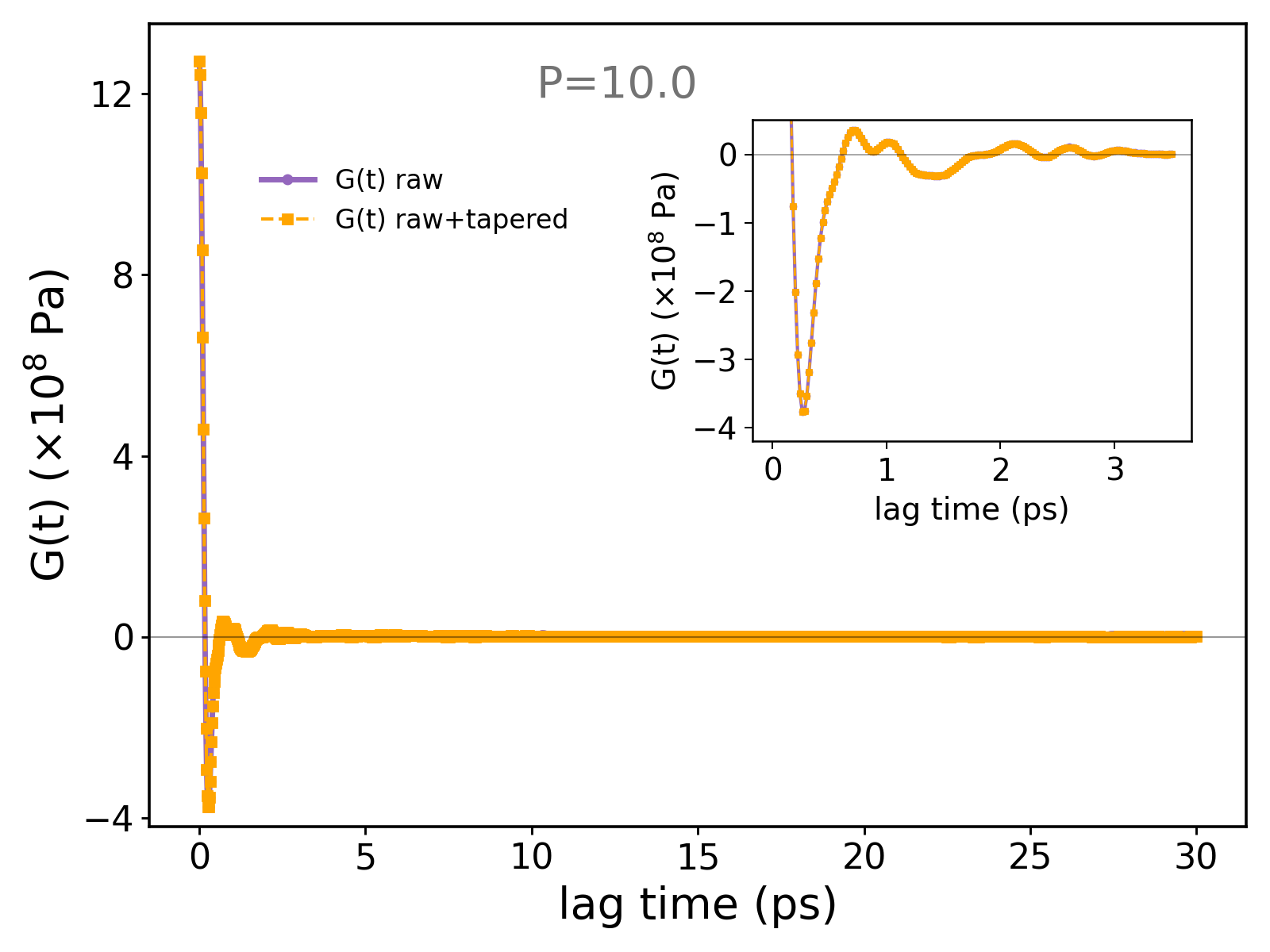}
  \includegraphics[width=0.32\textwidth]{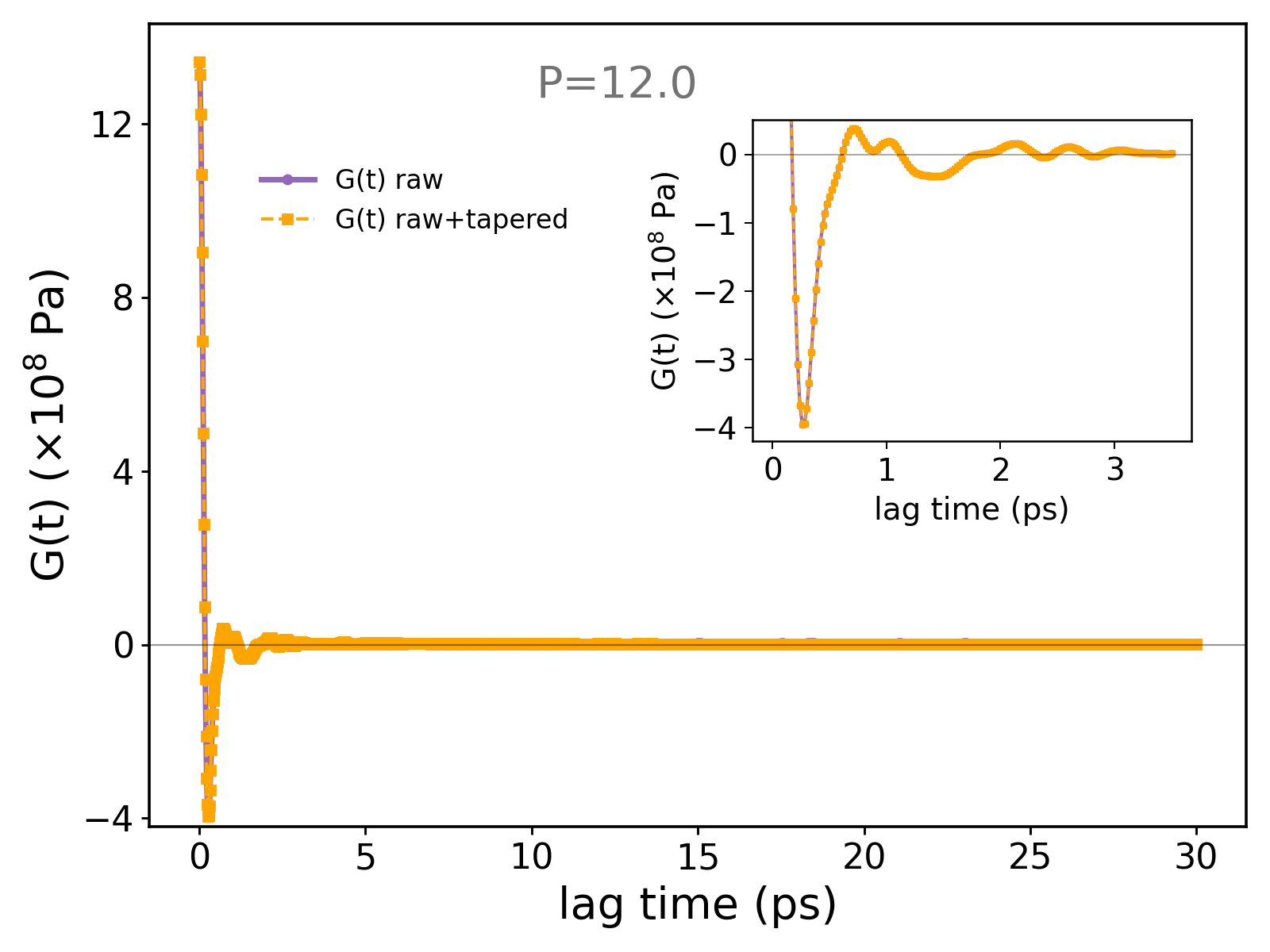}
  \caption{Shear-stress relaxation modulus $G(t)$ at pressures
  $P=2$--$12$~bar, calculated from Eq.~\eqref{eq:GK}. The curves are
  shown on a linear time axis to resolve the first negative minimum.
  Each inset enlarges the region surrounding this minimum. The
  interpolated positions and amplitudes are reported in
  Table~\ref{tab:short-time-response}.}
  \label{fig:Gt}
\end{figure*}

Figure~\ref{fig:Gt} shows the shear-stress relaxation modulus $G(t)$
obtained from Eq.~\eqref{eq:GK}. At every pressure, $G(t)$ decays rapidly
from its initial value, crosses zero, and reaches a negative minimum
before returning toward zero. The position and amplitude of the minimum
were determined by quadratic interpolation using the lowest sampled
point and its two nearest neighbors. The resulting values are listed in
Table~\ref{tab:short-time-response}.

\begin{table*}[htbp]
\centering
\caption{Pressure dependence of the position $t_{\min}$ and
magnitude $|G_{\min}|$ of the first negative minimum of $G(t)$,
the crossover frequency $\omega^*$ defined by
$G'(\omega^*)=G''(\omega^*)$, the corresponding characteristic
time $\tau^*=1/\omega^*$, and the dimensionless ratio
$\omega^*t_{\min}/\pi$.
The central values are obtained from the block-averaged
stress autocorrelation function, and the uncertainties
represent standard errors estimated from five nonoverlapping
trajectory blocks of approximately 196~ns each.
All quantities are evaluated independently for each block
before estimating their statistical uncertainties.}
\label{tab:short-time-response}
\begin{tabular}{cccccc}
\hline\hline
$P$ & $t_{\min}$ & $|G_{\min}|$ & $\omega^*$ & $\tau^*$
& $\omega^*t_{\min}/\pi$ \\
(bar) & (ps) & ($10^8$ Pa) & ($10^{13}$ rad/s) & (ps) & \\
\hline
 2 & $0.26976\pm0.00006$ & $1.7684\pm0.0012$
   & $1.288\pm0.003$ & $0.07765\pm0.00019$
   & $1.106\pm0.003$ \\

 4 & $0.26978\pm0.00002$ & $2.701\pm0.003$
   & $1.2899\pm0.0018$ & $0.07752\pm0.00011$
   & $1.1077\pm0.0016$ \\

 6 & $0.26960\pm0.00005$ & $3.1511\pm0.0026$
   & $1.295\pm0.004$ & $0.07723\pm0.00023$
   & $1.111\pm0.003$ \\

 8 & $0.26962\pm0.00005$ & $3.5147\pm0.0018$
   & $1.3047\pm0.0019$ & $0.07665\pm0.00011$
   & $1.1197\pm0.0016$ \\

10 & $0.26941\pm0.00007$ & $3.789\pm0.004$
   & $1.296\pm0.003$ & $0.07718\pm0.00017$
   & $1.1111\pm0.0024$ \\

12 & $0.26947\pm0.00004$ & $3.980\pm0.005$
   & $1.288\pm0.005$ & $0.07766\pm0.00029$
   & $1.104\pm0.004$ \\
\hline\hline
\end{tabular}
\end{table*}

The position of the minimum is essentially
pressure independent:
$t_{\min}=0.26961\pm0.00015$~ps
(mean $\pm$ standard deviation across the six
pressure points, calculated from the unrounded
values). In contrast, its magnitude
increases monotonically with pressure, from
$|G_{\min}|=1.768\times10^{8}$~Pa at 2~bar to
$3.980\times10^{8}$~Pa at 12~bar, an increase by a factor of
approximately 2.25. Remarkably, this factor is close to the geometric
compression factor identified from the pressure-dependent RDFs in our
recent study~\cite{bhattacharya2026structure}. The parallel scaling suggests that the enhanced
magnitude of the short-time stress anticorrelation primarily reflects
the increased local packing produced by volume compression, while the
pressure-independent $t_{\min}$ indicates that the associated recoil
timescale remains essentially unchanged.

The negative portion of $G(t)$ indicates a transient anticorrelation
of the fluctuating shear stress. A spontaneous stress fluctuation at
$t=0$ generates restoring forces that relax the local molecular
configuration. If this relaxation overshoots its initially
stress-balanced configuration, the instantaneous shear stress can
temporarily acquire the opposite sign, yielding
$\langle\delta\sigma_{\alpha\beta}(t)
\delta\sigma_{\alpha\beta}(0)\rangle<0$. No externally applied force is
required: through the fluctuation--dissipation relation, the decay of
spontaneous equilibrium stress fluctuations describes the corresponding
linear mechanical response. The negative minimum therefore indicates
a short-time recoil or backscattering of the local stress rather than
a negative equilibrium shear modulus.
Its occurrence at $t_{\min}\simeq 0.27$~ps,
well below the Langevin damping time
$\gamma^{-1}=5$~ps, is consistent with an
underdamped local response.
The sign-changing stress correlation distinguishes the resolved
short-time response from that of a passive generalized Maxwell model,
\begin{equation}
G_{\mathrm{M}}(t)=\sum_i G_i \exp(-t/\tau_i),
\qquad G_i>0,
\label{eq:generalized-Maxwell}
\end{equation}
which remains positive and decays monotonically. A minimal description
of a local configurational coordinate $q$ is instead
\begin{equation}
m\ddot{q}+\zeta\dot{q}+k_{\mathrm{eff}}q=\xi(t),
\label{eq:local-recoil}
\end{equation}
where $m$ and $\zeta$ represent an effective mass
and friction coefficient, respectively, and
$k_{\mathrm{eff}}$ represents the effective local
curvature of the configurational energy landscape.
Since the backbone bond lengths are constrained
in the present simulations, harmonic backbone
stretching is not an active dynamical degree of
freedom. Nevertheless, local configurational
motion arising from nonbonded, electrostatic,
and native-contact interactions, together with
the geometrical constraints imposed by chain
connectivity, can generate a restoring response.
When
\begin{equation}
\frac{k_{\mathrm{eff}}}{m}>
\left(\frac{\zeta}{2m}\right)^2,
\end{equation}
the local response is underdamped, and the associated stress
correlation can contain a negative, oscillatory component.
Interpreting the first negative minimum as
approximately one-half of a local oscillation
period, we obtain an estimated recoil frequency
$\pi/t_{\min}\simeq1.16\times10^{13}$~rad\,s$^{-1}$,
close to the spectral intersection
$\omega^*\simeq1.3\times10^{13}$~rad\,s$^{-1}$.

This correspondence supports an interpretation in terms
of inertial configurational recoil within a temporarily
constrained molecular environment, rather than a Maxwell
terminal-relaxation process.

Analogous inertial recoil and cage effects can
occur in molecular liquids, although their
quantitative timescale and spectral weight in
the present model depend on the bead masses,
interaction curvatures, Langevin friction, and
unresolved solvent dynamics. The effective
oscillator description suggests that increasing
the friction should weaken the negative lobe
of $G(t)$ by suppressing inertial recoil.

To examine this interpretation and distinguish the observed
response from possible numerical integration artifacts, we
performed additional simulations in which the Langevin
friction coefficient and integration timestep were
systematically varied while keeping the interaction
parameters and system density unchanged. The results of
these calculations are presented in Fig.~3 and discussed
in Sec.~III\,C.

\subsection{Frequency-dependent moduli}
The storage and loss moduli obtained from both the raw
and tapered stress relaxation functions are shown in
Fig.~2. The intersection frequencies reported in
Table~I are obtained from the raw, untapered spectra.
At each pressure, the two curves intersect at
an angular frequency
$\omega^{*}\simeq1.30\times10^{13}$~rad~s$^{-1}$. The period
associated with this angular frequency is
\begin{equation}
  T^{*}=\frac{2\pi}{\omega^{*}}\simeq0.48~\mathrm{ps},
\end{equation}
and the corresponding half-period is
\begin{equation}
  \frac{T^{*}}{2}=\frac{\pi}{\omega^{*}}
  \simeq0.24~\mathrm{ps}.
\end{equation}

Over the pressure range investigated, the magnitude
of the first negative minimum increases by a factor
of approximately $2.25$, whereas the relative variations
in $t_{\min}$ and $\omega^*$ remain within approximately
$0.14\%$ and $1.32\%$, respectively (Table~I).
The block analysis thus quantitatively establishes
the separation between the strongly pressure-dependent
response amplitude and the nearly pressure-independent
characteristic timescale.

\begin{figure*}[t]
  \centering
  \includegraphics[width=0.32\textwidth]{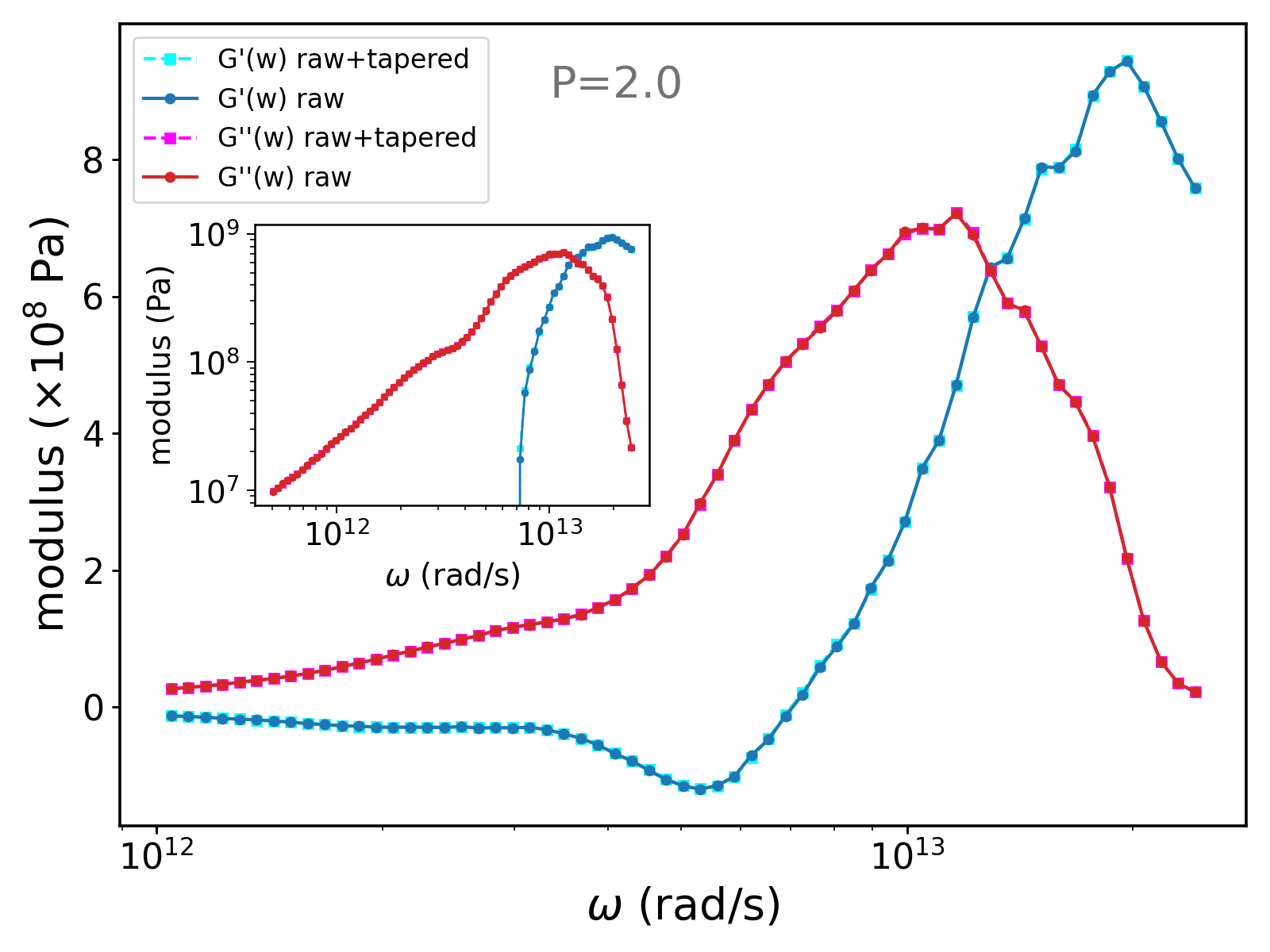}
  \includegraphics[width=0.32\textwidth]{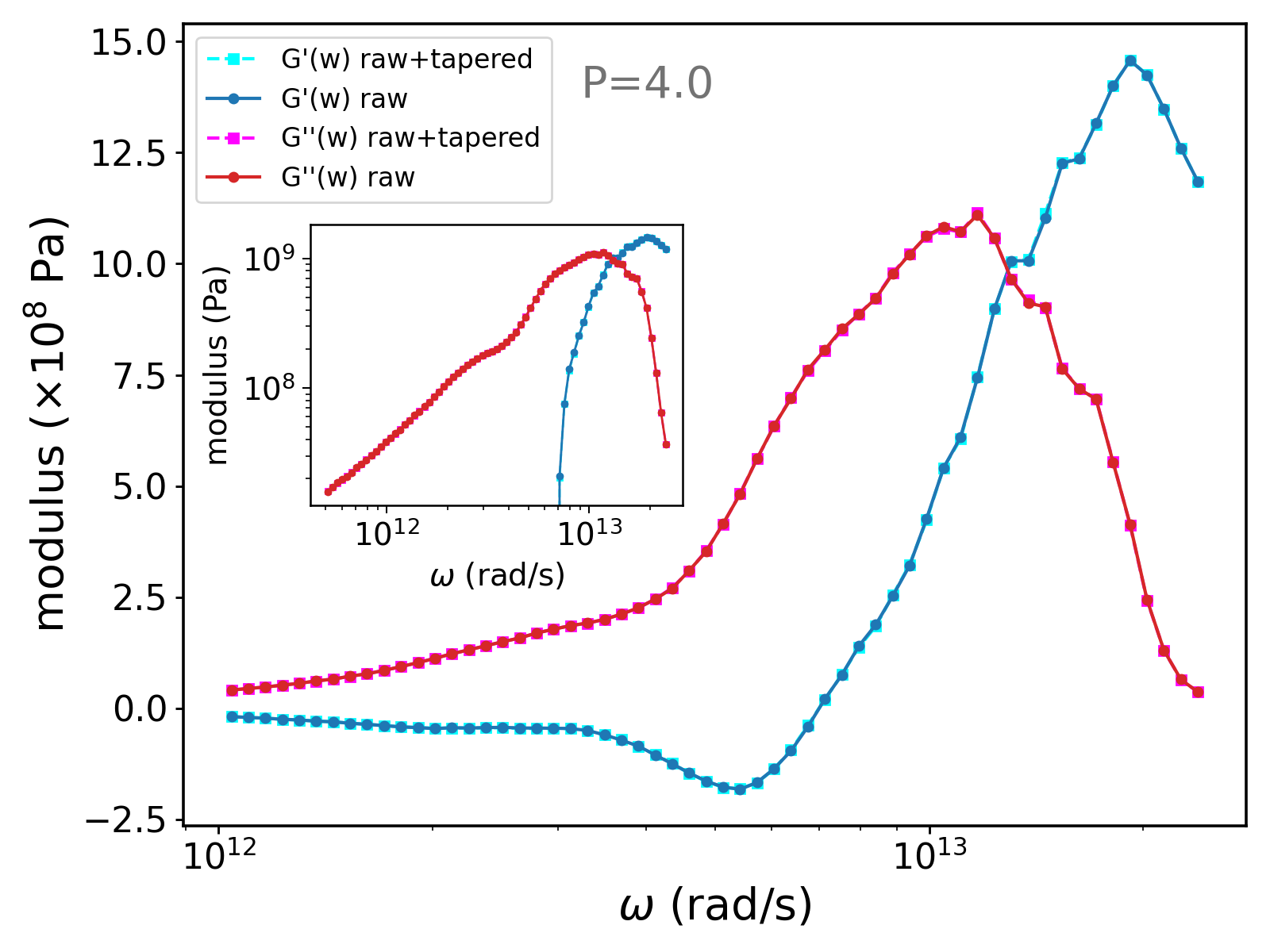}
  \includegraphics[width=0.32\textwidth]{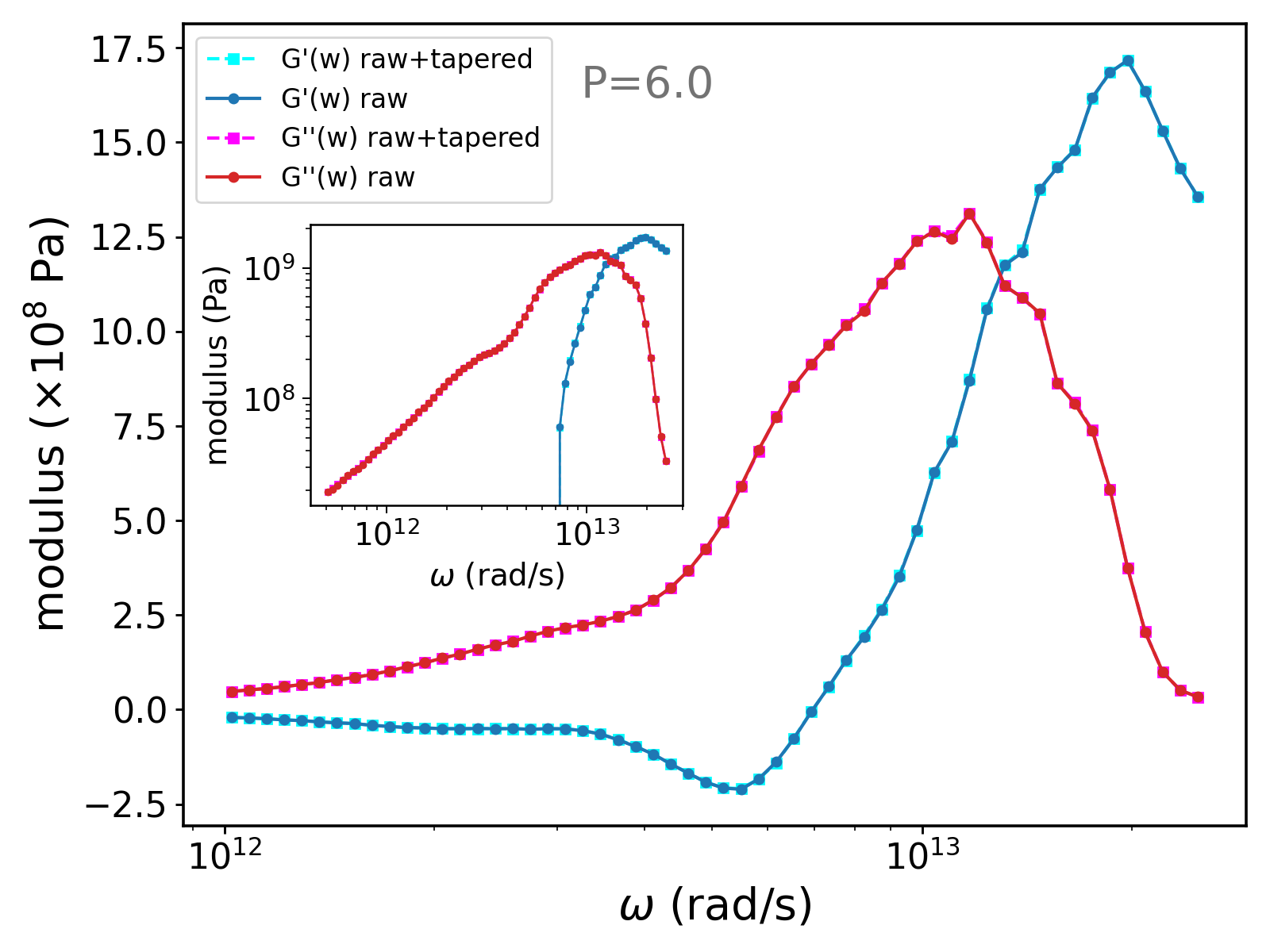}
  \includegraphics[width=0.32\textwidth]{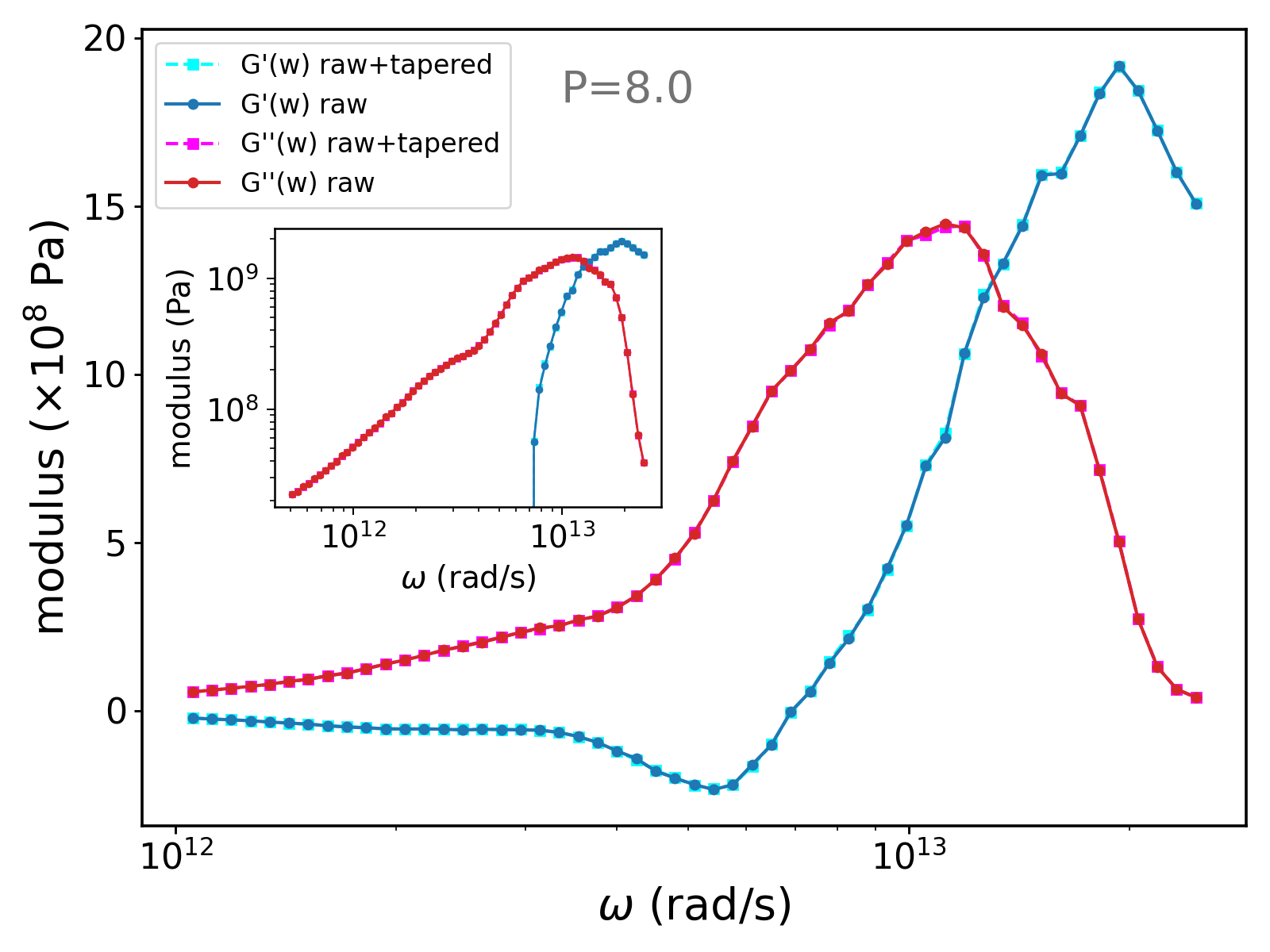}
  \includegraphics[width=0.32\textwidth]{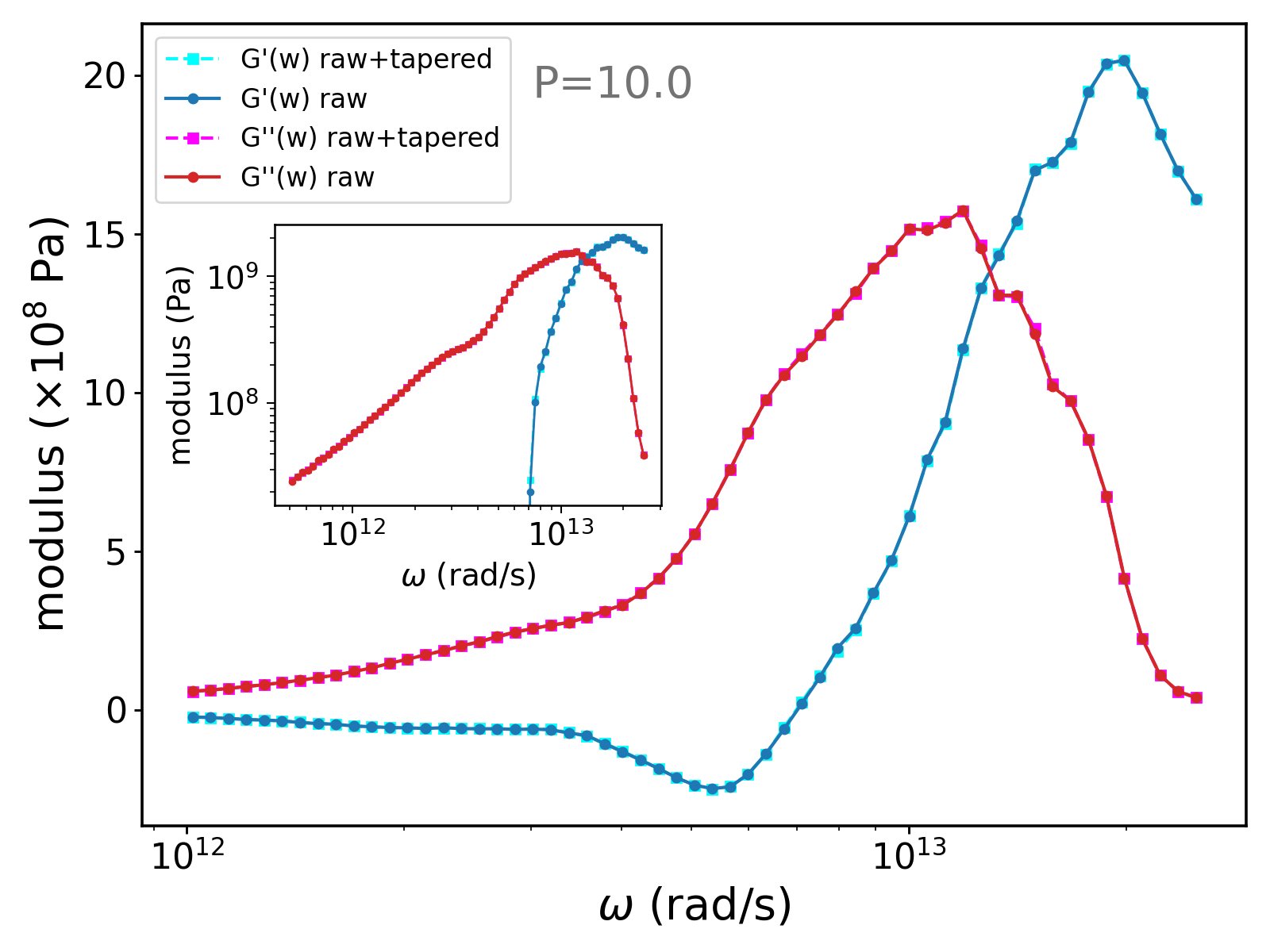}
  \includegraphics[width=0.32\textwidth]{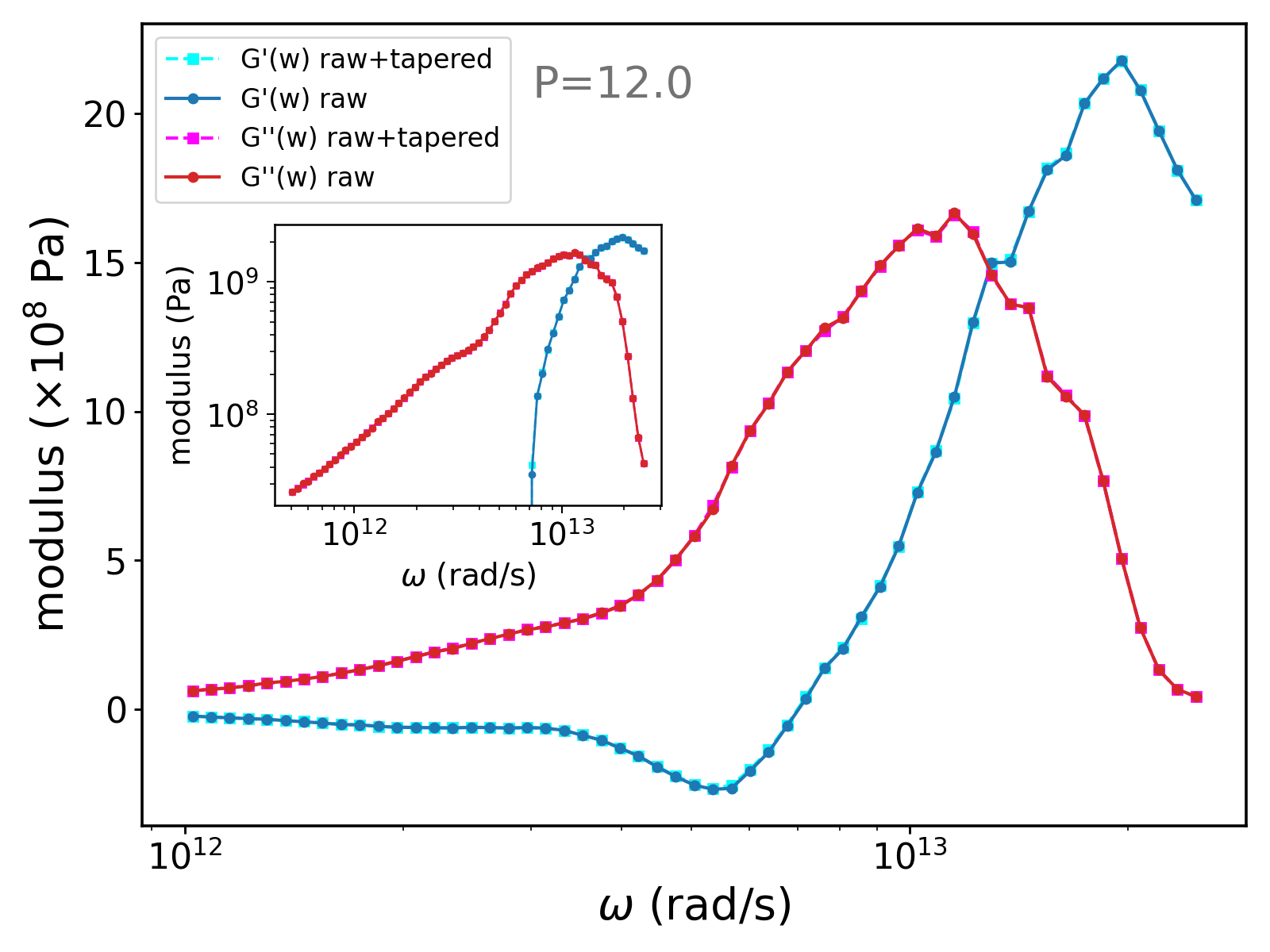}
\caption{Storage modulus $G'(\omega)$ and loss
modulus $G''(\omega)$ at pressures $P=2$--$12$~bar,
calculated from both the raw and raw-plus-tapered
stress relaxation functions using
Eq.~(\ref{eq:tapered_transform}) with $w=1$
and the raised-cosine taper, respectively.
Each inset enlarges the region near the intersection
$G'(\omega^*)=G''(\omega^*)$.
The intersection frequencies are reported in
Table~\ref{tab:short-time-response}.}
\label{fig:Gomega}
\end{figure*}
Using $t_{\min}$ to denote the time at which $G(t)$ reaches its first
negative minimum, we find that the dimensionless product
\begin{equation}
  \frac{\omega^{*}t_{\min}}{\pi}=1.110\pm0.005
\end{equation}
(mean $\pm$ standard deviation) across the six pressure
points) is nearly pressure independent.
Equivalently, the negative minimum of
$G(t)$ occurs at
\begin{equation}
  t_{\min}\simeq1.11\frac{\pi}{\omega^{*}}
  =1.11\frac{T^{*}}{2}.
\end{equation}
Thus, the time of the first negative minimum is close to one-half of
the period associated with the intersection frequency. This
correspondence suggests that the negative lobe in $G(t)$ and the
intersection of $G'(\omega)$ and $G''(\omega)$ reflect the same
short-time stress-response feature. The nearly pressure-independent value of
$\omega^{*}t_{\min}/\pi\simeq 1.11$ demonstrates that the first negative minimum
of $G(t)$ and the intersection of $G'(\omega)$ and $G''(\omega)$ are
two consistent time- and frequency-domain signatures of the same
short-time stress-response scale.

At frequencies below the intersection, the calculated spectra are
dominated by the loss response, $G''(\omega)>G'(\omega)$. The
available spectra do not, however, extend into a clean terminal regime
with the expected liquid-state scalings
$G'(\omega)\propto\omega^{2}$ and
$G''(\omega)\propto\omega$.
Accordingly, the intersection represents a high-frequency crossover
from a predominantly dissipative response,
$G''(\omega)>G'(\omega)$, to a predominantly elastic response,
$G'(\omega)>G''(\omega)$, associated with the local stress recoil
identified by the negative minimum of $G(t)$. It is therefore a
short-time, local mechanical crossover within the resolved spectral
window, rather than a macroscopic gel point or a signature of terminal
viscoelastic relaxation.
\begin{figure*}[t]
  \centering
  \includegraphics[width=0.32\textwidth]{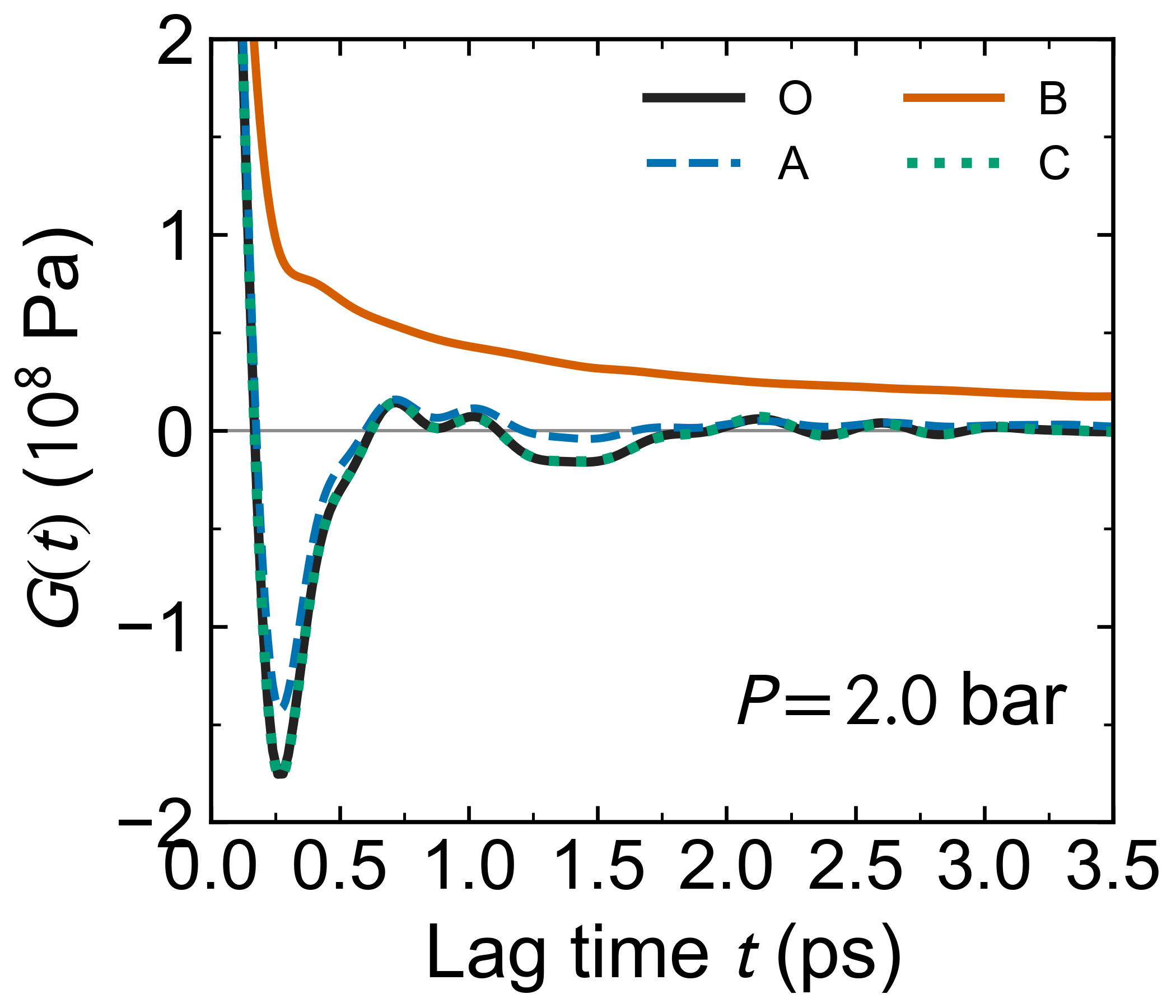}
  \includegraphics[width=0.32\textwidth]{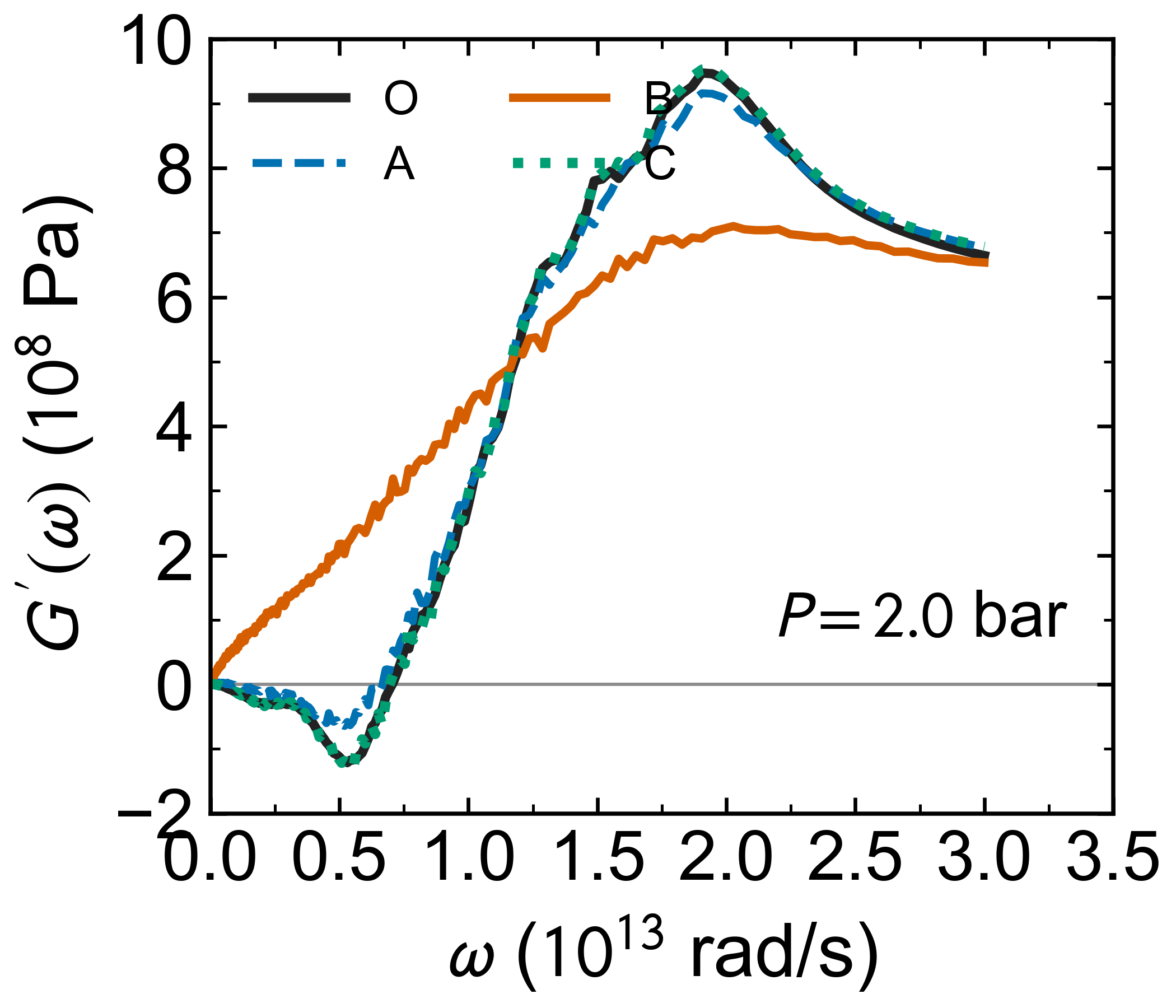}
   \includegraphics[width=0.32\textwidth]{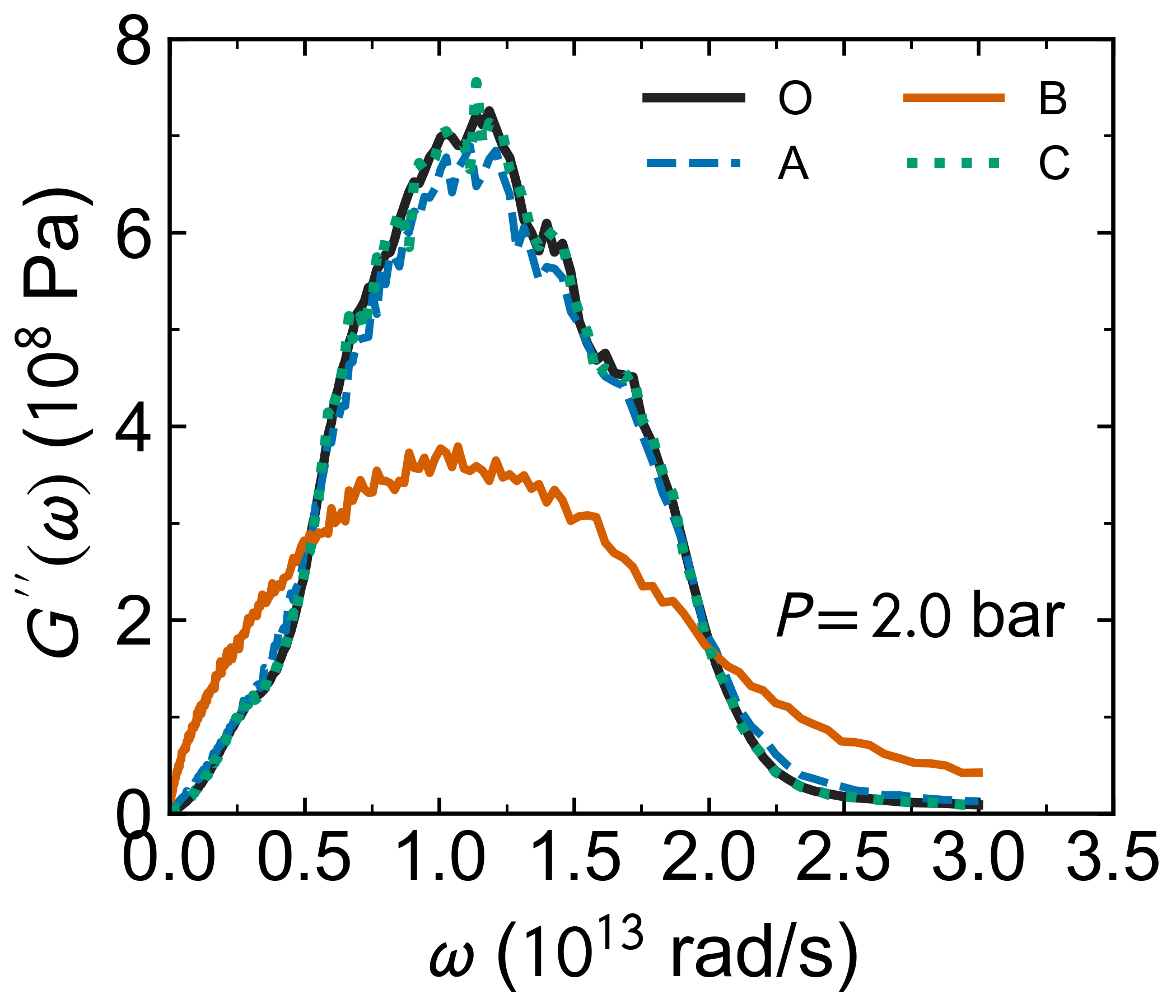}
\caption{Sensitivity of the short-time mechanical response
to Langevin friction and integration timestep at the density
corresponding to $P=2.0$~bar.
From left to right: $G(t)$, $G'(\omega)$, and $G''(\omega)$.
Runs O, A, and B correspond to friction coefficients
$\gamma=0.2$, 1.0, and 10.0~ps$^{-1}$, respectively,
with $\Delta t=0.01$~ps.
Run C corresponds to $\gamma=0.2$~ps$^{-1}$ and
$\Delta t=0.005$~ps.
All curves are obtained from 100~ns trajectories without
smoothing or tapering, using $t_{\max}=100$~ps.
\label{fig:friction-timestep}}
\end{figure*}
\subsection{Sensitivity to Langevin Friction
and Integration Timestep}
Figure~\ref{fig:friction-timestep} compares the
short-time stress relaxation and frequency-dependent
moduli obtained from the four simulations at the
density corresponding to $P=2.0$~bar.
The results for runs O and C are nearly
indistinguishable, demonstrating that halving the
integration timestep from 0.01 to 0.005~ps does
not appreciably alter the resolved mechanical
response.

Increasing the Langevin friction coefficient by
a factor of five (run A) reduces the magnitude
of the first negative minimum of $G(t)$ while
leaving its position nearly unchanged.
A further tenfold increase in friction (run B)
suppresses the negative minimum and produces
a slower, positive decay over the time interval
shown.

The corresponding frequency-dependent moduli
also exhibit a systematic dependence on friction.
In particular, increasing friction reduces the
height and broadens the peak of the loss modulus.

These observations support an inertial contribution
to the short-time stress response and establish
its robustness with respect to the integration
timestep tested here. However, they do not uniquely
identify the microscopic origin of the stress recoil.
A systematic investigation of bead-mass dependence
and a decomposition of the stress correlations,
including contributions from constraint forces,
would provide further insight into its origin.
\subsection{Mean-squared displacements}
\label{sec:MSD}
\begin{figure*}[t]
  \centering
\includegraphics[width=0.32\textwidth]{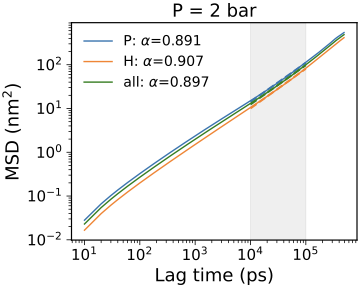}
\includegraphics[width=0.32\textwidth]{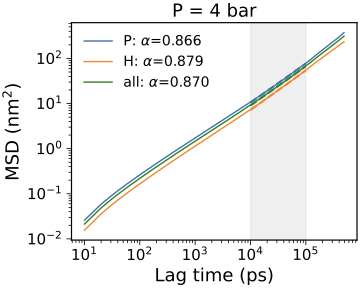}
\includegraphics[width=0.32\textwidth]{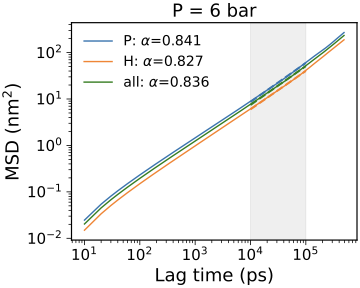}
\includegraphics[width=0.32\textwidth]{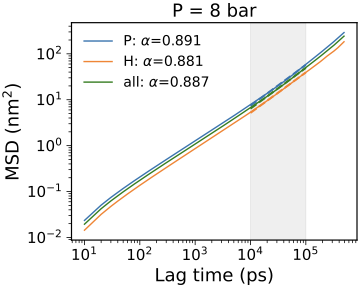}
\includegraphics[width=0.32\textwidth]{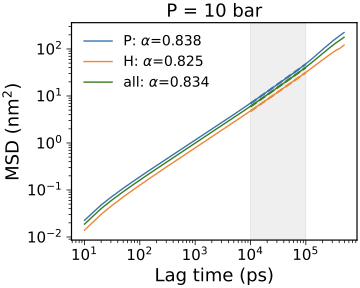}
\includegraphics[width=0.32\textwidth]{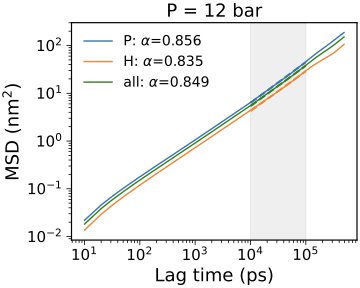}
  \caption{Mean-squared displacements of the Prothymosin-$\alpha$
  and Histone H1 chain centers of mass and the combined P+H average
  at pressures $P=2$--$12$~bar. The panels correspond, from left to
  right, to $P=2$, 4, and 6~bar in the top row and $P=8$, 10, and
  12~bar in the bottom row. The MSDs were calculated from unwrapped
  coordinates according to Eq.~\eqref{eqn:MSD-method}.}
  \label{fig:MSD}
\end{figure*}
\begin{figure*}
  \includegraphics[width=0.9\textwidth]{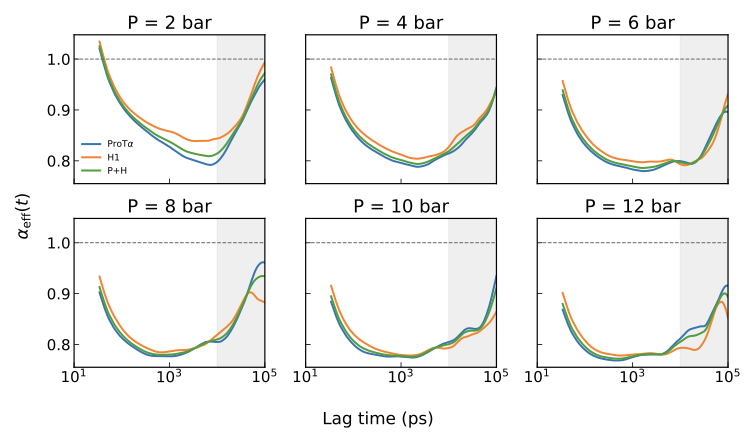}
  \caption{Local logarithmic exponent
$\alpha_{\mathrm{eff}}(t)$ of the mean-square
displacement for ProT$\alpha$, H1, and the combined
protein population at six pressures.
The shaded region indicates the common fitting
interval used to obtain the effective exponents
reported in Table~\ref{tab:msd-exponents}.
The horizontal dashed line corresponds to the
Fickian diffusion limit, $\alpha_{\mathrm{eff}}=1$.}
\label{fig:alpha-eff}
  \end{figure*}
Figure~4 shows the unwrapped-coordinate MSDs of the
Prothymosin-$\alpha$ and Histone H1 chain centers of
mass, together with the combined P+H average.
The MSDs over the common time interval
$10^4 \leq t \leq 10^5$~ps were fitted to the
power-law form in Eq.~(10).
The resulting effective exponents $\alpha$ and
their estimated uncertainties are reported in
Table~\ref{tab:msd-exponents}.

The fitted exponents lie in the range
$0.82 \lesssim \alpha \lesssim 0.91$,
indicating subdiffusive motion at all six pressures
over the selected fitting interval.
Although the exponents generally decrease relative
to their values at 2~bar, their pressure dependence
is nonmonotonic.
The species-resolved and combined P+H exponents
remain closely similar at each pressure, despite
the differences in molecular architecture and
conformational relaxation times of the two
protein species.

To further characterize the time-dependent nature
of translational motion, Fig.~\ref{fig:alpha-eff}
shows the local logarithmic exponent
$\alpha_{\mathrm{eff}}(t)$ defined in Eq.~(9).
The local exponent was calculated using a centered
linear regression in logarithmic coordinates over
a window of 0.5 decades.

At all six pressures, $\alpha_{\mathrm{eff}}(t)$
exhibits a nonmonotonic dependence on lag time.
Following an initial decrease, the local exponent
exhibits a broad minimum before increasing toward
unity at longer times.
The minimum generally becomes deeper and shifts
toward shorter lag times with increasing pressure.

This behavior is consistent with transient caging
of the protein molecules by their neighbors,
followed by progressive release from confinement
through molecular rearrangements.
The remarkably similar behavior of the two protein
species suggests a common physical mechanism
governing their translational dynamics.

The shaded region in Fig.~\ref{fig:alpha-eff}
shows that the fitting interval predominantly
captures the recovery from the subdiffusive minimum
toward the Fickian limit.
The exponents reported in
Table~\ref{tab:msd-exponents} should therefore
be interpreted as effective subdiffusive exponents
over the prescribed fitting interval rather than
as asymptotic scaling exponents.
Although $\alpha_{\mathrm{eff}}(t)$ increases
toward unity at longer times, a sustained Fickian
regime is not established by the present analysis.
We therefore do not extract terminal diffusion
coefficients from these fits.

The MSD fitting window, $10^4$--$10^5$~ps,
lies approximately five to six orders of magnitude
above the inverse-frequency timescale
$\tau^* \simeq 0.077$~ps.
This large separation supports the interpretation
of the spectral intersection as a short-time
stress response distinct from the much slower
translational dynamics resolved by the MSDs.
The present calculations therefore identify widely
separated dynamical regimes, while the terminal
Fickian and rheological regimes remain unresolved
within the available analysis windows.

\begin{table}[htbp]
\centering
\caption{Effective MSD exponents $\alpha$ obtained
from power-law fits over the common time interval
$10^4 \leq t \leq 10^5$~ps.
The central values are obtained from the full
980~ns trajectories, and the uncertainties represent
estimated standard errors from four non-overlapping
trajectory blocks of approximately 245~ns each.}
\label{tab:msd-exponents}
\begin{tabular}{cccc}
\hline\hline
$P$ (bar) & ProT$\alpha$ & H1 & P+H \\
\hline
 2 & $0.891\pm0.024$ & $0.907\pm0.014$ & $0.897\pm0.019$ \\
 4 & $0.866\pm0.020$ & $0.879\pm0.009$ & $0.870\pm0.013$ \\
 6 & $0.841\pm0.015$ & $0.827\pm0.011$ & $0.836\pm0.007$ \\
 8 & $0.891\pm0.016$ & $0.881\pm0.018$ & $0.887\pm0.016$ \\
10 & $0.838\pm0.032$ & $0.825\pm0.009$ & $0.834\pm0.020$ \\
12 & $0.856\pm0.015$ & $0.835\pm0.030$ & $0.849\pm0.012$ \\
\hline\hline
\end{tabular}
\end{table}

\section{Physical interpretation and experimental outlook}
\label{sec:interpretation_outlook}
The principal result is the separation of a pressure-dependent
response amplitude from a nearly pressure-independent short-time
scale. Compression deepens the first negative minimum of $G(t)$ by a
factor of approximately 2.25, close to the geometric compression factor
identified from the pressure-dependent RDFs
in our recent study~\cite{bhattacharya2026structure},
while leaving its position essentially fixed at
$t_{\min}\simeq0.27$~ps. The intersection
$G'(\omega^*)=G''(\omega^*)$ is likewise nearly pressure independent,
with $\omega^*\simeq1.3\times10^{13}$~rad~s$^{-1}$.
The dimensionless ratio
$\omega^*t_{\min}/\pi=1.110\pm0.005$
[Eq.~(16)] shows that the negative minimum
occurs close to one-half of the period
associated with $\omega^*$.

The negative lobe and the spectral
intersection are therefore consistent time- and frequency-domain
signatures of the same local stress-recoil process. Pressure primarily
strengthens this response through increased local packing without
appreciably changing its characteristic time.

The intersection represents a crossover from a loss-dominated response,
$G''(\omega)>G'(\omega)$, to a storage-dominated response,
$G'(\omega)>G''(\omega)$, as the observation frequency becomes too
high for local configurations to rearrange dissipatively. It is
therefore a local mechanical crossover rather than a terminal
viscoelastic relaxation, macroscopic gel point, or liquid-to-solid
transition. This interpretation is consistent with
$\omega^*/\gamma\simeq 65$: the recoil occurs on a timescale shorter
than the Langevin damping time. The feature is also numerically
resolved, since the associated period
$T^*=2\pi/\omega^*\simeq0.48$~ps contains approximately 24 stored
stress values.

A plausible physical scenario is that the short-time stress
recoil reflects collective vibrational excitations within
the transient intermolecular network. On these timescales,
the network remains effectively intact and may support
elastic excitations despite its fluid-like character at
longer times. However, the near invariance of $\omega^*$
as the simulation box length decreases from approximately
$23.0$ to $17.4$~nm does not readily support an interpretation
in terms of the fundamental system-spanning acoustic mode,
for which $\omega \propto L^{-1}$ at constant sound velocity.
Collective vibrational excitations over shorter length
scales remain a possibility. Establishing their spatial
extent and dispersion characteristics would require
further investigation.

Previous comparisons of residue-level
coarse-grained models with implicit solvent
have suggested an acceleration of certain
dynamical processes by approximately three
orders of magnitude relative to experiment
~\cite{bhattacharya2026structure,watanabe2025diffusion}.
If, for illustrative purposes, we apply the
same time-rescaling factor to the local
mechanical response identified here,
$t_{\mathrm{physical}}\simeq 10^3t_{\mathrm{CG}}$,
the first minimum moves from 0.27~ps to
approximately 0.27~ns, while $\omega^*$ maps
to approximately $1.3\times10^{10}$~rad\,s$^{-1}$,
or $f^*=\omega^*/(2\pi)\simeq 2.1$~GHz.
The corresponding period is approximately
0.48~ns.

This places the predicted local crossover in
a frequency range accessible, in principle, to GHz mechanical
spectroscopies such as Brillouin light scattering and related
high-frequency scattering methods. Such measurements would not
necessarily provide a direct determination of the shear moduli
reported here, but they could test whether the condensate exhibits an
analogous local elastic--dissipative crossover on subnanosecond
timescales.

This comparison must remain qualitative because time rescaling alone
does not calibrate bead inertia, thermostat friction, interaction
curvature, or solvent-mediated dissipation. It also does not convert
the local crossover into a collective terminal mode. Indeed, the
chain-center MSDs remain subdiffusive over $10^4$--$10^5$~ps, showing
that the simulations do not reach either an unambiguous Fickian regime
or terminal rheological relaxation. The calculation therefore reveals
two well-separated dynamical regimes: a local subnanosecond stress
recoil and much slower collective translational motion.

The absence of explicit counterions introduces an additional
limitation. Although electrostatic screening is included through an
effective screened Coulomb interaction, ion condensation, partitioning,
release, and ion-mediated friction are not represented dynamically.
Explicit ions could shift or broaden the crossover by modifying both
intermolecular interactions and relaxation pathways, but its direction
cannot be predicted from the present calculations.

Residue-level coarse-grained polymer models have successfully explained
a wide range of experimental structural, thermodynamic, and dynamical
observations. The present results nevertheless show that parameter sets
validated against these properties do not necessarily provide a
quantitatively transferable shear-modulus spectrum or establish a
long-time modulus plateau. This limitation motivates further refinement
of coarse-grained dynamical models, particularly their treatment of
bead inertia, friction, solvent-mediated dissipation, and ionic degrees
of freedom.

The calculated spectrum should therefore be viewed as a testable
prediction of the specified coarse-grained dynamical model rather than
as a quantitatively calibrated experimental spectrum. Its principal
physical result is nevertheless clear: compression strengthens a
non-Maxwellian local stress recoil without substantially changing its
timescale. Experiments in the GHz regime, together with simulations
that systematically vary bead mass, friction, solvent dissipation, and
ion representation, provide a concrete route for determining whether
this local mechanical crossover persists in physical
Prothymosin-$\alpha$--Histone H1 condensates.

\section{Acknowledgements}
All computations were performed using the STOKES High-Performance Computing Cluster at the University of Central Florida. The author thanks Kresten Lindorff-Larsen for the invitation to contribute to this special issue and Robert Best for his hospitality at the Laboratory of Chemical Physics during the author’s sabbatical, when the companion study was initiated.
\bibliographystyle{unsrt} 
\bibliography{Master_IDP_References.bib}
\end{document}